%% file: main.tex
\documentclass[11pt,a4paper]{article}
\usepackage[T1]{fontenc}
\usepackage[utf8]{inputenc}
\usepackage{lmodern}
\usepackage[margin=22mm]{geometry}
\usepackage{amsmath,amssymb,bm,mathrsfs}
\usepackage{graphicx,booktabs}
\usepackage{microtype}
\usepackage{cite}
\usepackage[section]{placeins}
\usepackage[font=small,labelfont=bf]{caption}
\usepackage[hidelinks]{hyperref}
\hypersetup{
 pdftitle={Spatio-temporal coherence in femtosecond Raman scattering: the interplay of molecular dynamics, optical phase and propagation},
 pdfauthor={Francesco Vergari, Francesco Mazza, Michele Marrocco, Ali Hosseinnia},
 pdfkeywords={Femtosecond coherent Raman scattering, spatial phase coherence, ultrafast nonlinear optics, coherent propagation}
}
\newcommand{\ii}{\mathrm{i}}
\newcommand{\dd}{\mathrm{d}}
\newcommand{\rv}{\boldsymbol r}
\newcommand{\nv}{\boldsymbol n}
\newcommand{\kv}{\boldsymbol k}
\newcommand{\Hv}{\mathsf H}
\newcommand{\Id}{\mathsf I}
\newcommand{\fs}{\mathrm{fs}}
\newcommand{\ps}{\mathrm{ps}}
\newcommand{\Qref}{Q_{\mathrm{ref}}}
\title{Spatio-temporal coherence in femtosecond Raman scattering: the interplay of molecular dynamics, optical phase and propagation}
\author{\begin{minipage}{0.94\textwidth}\centering
\normalsize
\href{https://orcid.org/0009-0002-0658-2446}{Francesco Vergari}$^{1,2}$,
\href{https://orcid.org/0000-0003-4406-8034}{Francesco Mazza}$^3$,\\[2pt]
\href{https://orcid.org/0000-0002-5279-9497}{Michele Marrocco}$^{2,*}$,
\href{https://orcid.org/0000-0002-8358-2477}{Ali Hosseinnia}$^{4,*}$\\[8pt]
\small
$^1$Dipartimento di Fisica, Universit\`a di Roma ``La Sapienza'', Roma I-00185, Italy\\[2pt]
$^2$ENEA, via Anguillarese 301, Roma I-00123, Italy\\[2pt]
$^3$Faculty of Aerospace Engineering, Delft University of Technology, Kluyverweg 1, 2629 HS Delft, The Netherlands\\[2pt]
$^4$The Scientific Instrumentation and Process Technology, Luxembourg Institute of Science and Technology, Belvaux, L-4422, Luxembourg\\[6pt]
$^*$Correspondence:
\href{mailto:Ali.Hosseinnia@list.lu}{Ali.Hosseinnia@list.lu};
\href{mailto:michele.marrocco@enea.it}{michele.marrocco@enea.it}
\end{minipage}}
\date{}

\begin{document}
\maketitle

\begin{abstract}
Generation, manipulation, and imaging of light resulting from femtosecond Raman coherence are investigated for gas molecules without resting on spectral dispersion or conventional time-resolved detection of the rotational manifold. The objective is achieved in the non-collinear phase-matched geometry that isolates the transverse optical field carrying information about molecular evolution while its homodyne detection transforms the temporal information into a spatially resolved photonic signal at a CCD. We describe how the recorded pattern is governed not only by the molecular response but also by coherent optical propagation, wavefront curvature, diffraction, and interference throughout the collection system. By combining position-dependent excitation and probing times, finite pulse durations, optical wavefront curvature and coherent diffraction, the forward model connects the molecular Raman polarization to the detected intensity distribution and reproduces qualitative features of the nitrogen patterns. A shared detector-plane field calibration accounts for incompletely characterized optical conditions and improves agreement with nitrogen measurements, with further comparisons at a later revival and for overlapping
nitrogen and oxygen responses in air. These results establish spatial wavefront propagation as a fundamental element of single-shot coherent Raman photonics and define key optical requirements for quantitative imaging, instrumental phase diagnostics, and gas thermometry.
\end{abstract}

\section{Introduction}
\label{sec:introduction}
Coherent Raman scattering (CRS) transfers optical phase information of two laser fields to a molecular medium through a coherent excitation process and converts the driven molecular coherence back into radiation through interaction with a delayed probe field  \cite{Rigneault2018}. It has found widespread applications in bioimaging and microscopy \cite{Freudiger2008, Camp2015, Polli2018, Zhang2018, Zhang2021}, but CRS also provides access to imaging diagnostics of gaseous environments \cite{Bohlin_2014, Mazza2021}, as well as chemical imaging in more complex liquids \cite{Ideguchi2013}. Here, we focus on ultrafast CRS imaging for gas-phase diagnostics. Conventional time-resolved measurements assemble the
molecular evolution through successive probe-delay
acquisitions, making them poorly suited to rapidly evolving
or non-reproducible samples. Spatial encoding offers an alternative: the relative arrival times of crossing ultrashort pulses (BOXCARS geometry \cite{Eckbreth1978}) vary across their interaction region, mapping temporal evolution onto the transverse intensity distribution recorded on a CCD in a single shot \cite{hosseinnia2026spatial, Vergari:26}.

Spatial encoding was first demonstrated in extended volumes of homogeneous liquids \cite{paskover2007single, paskover2010four, shalit2012time}. Our experimental work demonstrated spatial phase coherence in gas-phase homodyne images~\cite{hosseinnia2026spatial},
while a complementary theoretical study explored geometrical
control of the spatial encoding~\cite{Vergari:26}. The influence of beam geometry on temporal resolution has long been recognized in ultrafast spectroscopy
~\cite{diels1996ultrashort}. In femtosecond Raman-induced polarization spectroscopy of
nitrogen and carbon dioxide, Lavorel et al.\ accounted for broadening associated with the pump--probe crossing angle and spatial beam profiles by using effective pulse durations
of $120$--$150\,\mathrm{fs}$ rather than the measured $90\,\mathrm{fs}$~\cite{lavorel2000}. This illustrates why the temporal resolution of the
measurement need not equal the independently measured
laser-pulse duration. In this work, we complement our experimental effort by a comprehensive description establishing criteria for modeling the generation, propagation and detection of femtosecond rotational CRS (fs-RCRS) signals.

The BOXCARS configuration adopted here presents specific challenges owing to the strong spectral overlap between incident and generated fields. A rigorous description must distinguish the local pump–probe delay, which governs molecular coherence dynamics, from the optical phase, which determines the interference of radiation emitted across the interaction volume. The accessible temporal window is set by the overlap extent along the spatial delay gradient and the corresponding delay variation. In our experimental arrangement, an extended interaction region is obtained by crossing the beams at different positions and angles through a common focusing lens, away from its nominal focal plane. This geometry couples spatial encoding to off-axis focusing and wavefront curvature, introducing optical contributions that are difficult to characterize independently.

Further complications arise from spatiotemporal couplings in ultrashort-pulse propagation \cite{akturk2010spatio}. Angular dispersion, spatial chirp and pulse-front tilt introduce correlations between optical frequency, propagation direction, transverse position and arrival time \cite{akturk2004pulse}. Chromatic focusing and aberrations, particularly astigmatism, further modify the spatiotemporal structure of focused pulses \cite{bor1989distortion, gonzalez2011aberrations}. These effects must be distinguished from wavefront curvature to correctly interpret spatially resolved signals in terms of molecular dynamics.

The detected response also depends on coherent propagation through the collection optics. Fields emitted from different source positions must be propagated and superposed before intensity detection \cite{belabas2005three, gachet2008background}. Consequently, the measured transverse distribution depends on the collection geometry and observation plane, whether an image plane, Fourier plane or intermediate Fresnel plane. Although ideal lossless propagation conserves the total spectral energy, it redistributes the transverse intensity and can therefore modify the temporal information encoded in individual camera pixels. Finite apertures and spectrometer slits introduce additional collection effects.

To address these issues, we develop a forward model connecting local molecular excitation to camera detection. It incorporates position-dependent pump and probe arrival times, finite pulse durations, rotational dynamics, wavefront curvature and coherent field propagation through a specified collection geometry. Planar pulse fronts are assumed to isolate these contributions. To account for residual optical effects that cannot be fully characterized, we introduce a reduced detector-plane calibration based on a shared complex kernel acting on the molecular response before intensity detection, thereby preserving coherent interference. The kernel is determined from a nitrogen half-revival measurement, with pulse durations and experimental delays held fixed, and subsequently compared with measurements near twice the nitrogen revival period and with overlapping nitrogen and oxygen responses near the full nitrogen revival.

Finally, the results motivate controlled beam diameters and
crossing angles to set the encoded delay window, together
with spatial selection and imaging at a defined
magnification. This framework connects molecular coherence
dynamics with beam geometry and coherent propagation,
providing a basis for more predictable single-shot
spectroscopy and thermometry.

\section{Experimental arrangement and phenomenological aspects}
\label{sec:experiment}

\begin{figure}[!htbp]
 \centering
 \includegraphics[width=12.5cm]{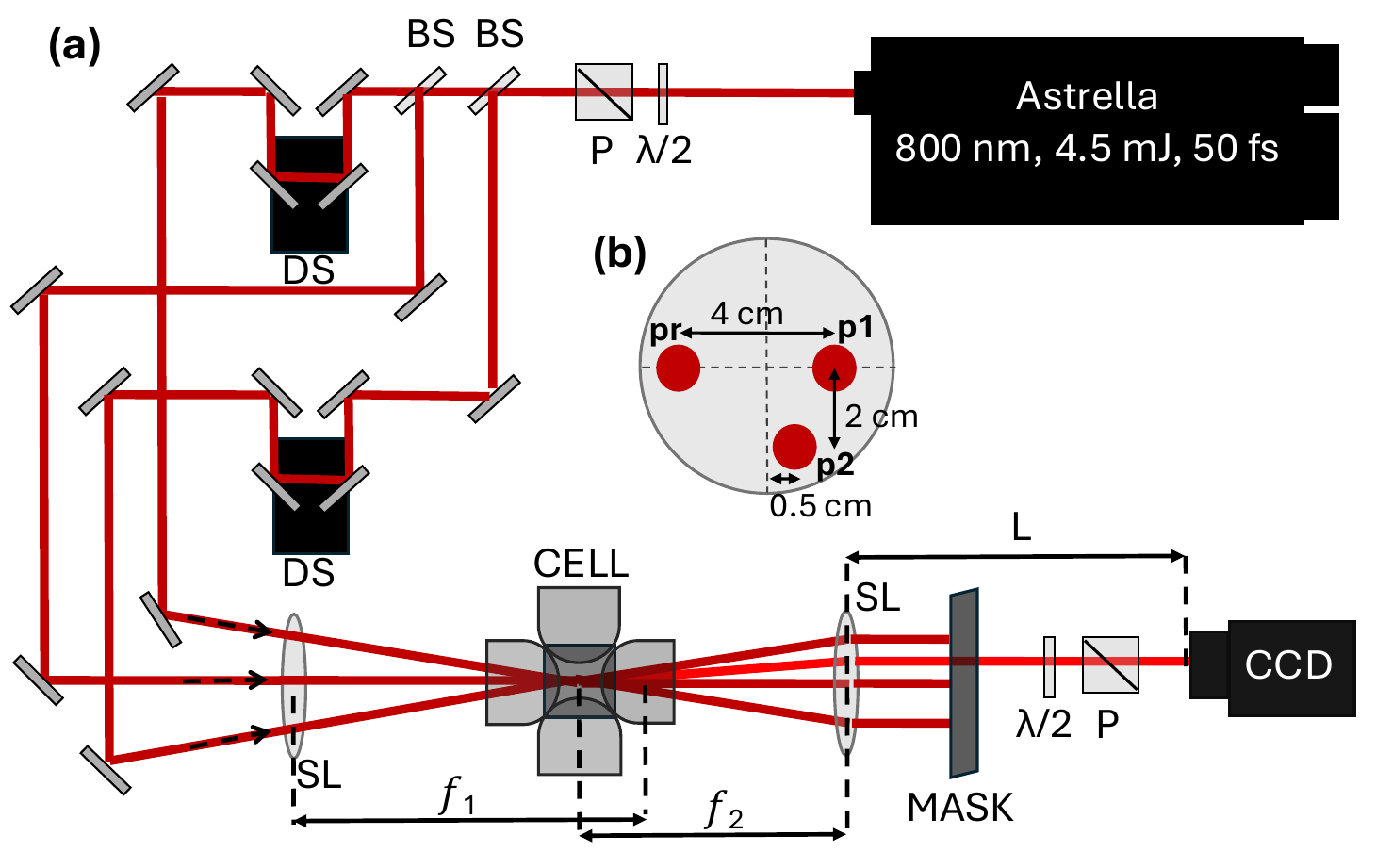}
 \caption{
 Experimental arrangement.
 (a) The excitation pulses $\mathrm{p_1}$ and $\mathrm{p_2}$
 and the delayed probe $\mathrm{pr}$ intersect in the cell
 before the nominal focal plane of lens $f_1$.
 Lens $f_2$ collects the signal, which passes through a
 spatial mask and reaches the CCD at a lens-to-camera
 distance $L$. Arrows indicate propagation directions.
 (b) Transverse arrangement of the incident beams at
 the focusing lens.
 BS: beam splitter; DS: delay stage; P: polarizer;
 $\lambda/2$: half-wave plate; SL: spherical lens.
 The drawing is schematic and not to scale.
 }
 \label{fig:experimental_setup}
\end{figure}

The experimental setup is illustrated in
Fig.~\ref{fig:experimental_setup}. The three incident pulses
are derived from a single Ti:Sapphire laser system
(Coherent, Astrella), centred at $803.2\,\mathrm{nm}$.
The pulse duration measured by autocorrelation before the
focusing lens is approximately $50\,\mathrm{fs}$ in intensity
full width at half maximum (FWHM). The laser output has a
pulse energy of $4.5\,\mathrm{mJ}$ and a nominal beam size
of approximately $11\,\mathrm{mm}$. A half-wave plate
attenuator before beam division controls the energy
delivered to the experiment.

Successive beam splitters divide the output into two
excitation pulses, $\mathrm{p_1}$ and $\mathrm{p_2}$, and
the probe, $\mathrm{pr}$. Mechanical delay stages control
their relative arrival times. The pumps are adjusted to
coincide at the centre of the interaction region; scanning
the probe delay then samples the subsequent molecular
evolution.

The beams traverse a common spherical focusing lens
($f_1=50\,\mathrm{cm}$) at different transverse positions
and incidence angles relative to its optical axis.
They intersect in a folded BOXCARS geometry~\cite{Eckbreth1978},
inside an optical cell before the nominal focal plane.
All measurements were performed at a pressure of
$1\,\mathrm{bar}$.
This arrangement provides an extended overlap, whose size
and crossing angles together determine the range of
relative pulse-arrival times across the excited region.
The beam positions at the focusing lens are indicated
in Fig.~\ref{fig:experimental_setup}(b).

The generated coherent signal propagates in a direction
separated from the incident beams. A second lens ($f_2=40\,\mathrm{cm}$) collects
it, and a spatial mask selects the signal before detection.
The collection geometry and detector position enter the
propagation model described below.

The signal is recorded using a thermoelectrically cooled,
back-illuminated CCD camera (Newton 940, Andor-Oxford),
with a quantum efficiency of approximately $77\%$ at
$800\,\mathrm{nm}$. The detector is positioned at
$L=68\,\mathrm{cm}$ from the collection lens, with its
sensor plane perpendicular to the nominal collection axis.
Each frame records the two-dimensional signal at a selected
probe delay. Following a fixed, small pixel region through
the scan also produces a local temporal trace, comparable
to a conventional time-resolved CRS measurement
~\cite{lavorel2000,stauffer2014time}.
The delay calibration was obtained by matching temporal
features in such a region to the calculated nitrogen
response with finite excitation and probe durations,
using rotational revivals across an approximately
$20\,\mathrm{ps}$ scan.

\begin{figure}[!htbp]
 \centering
 \includegraphics[width=11.25cm]{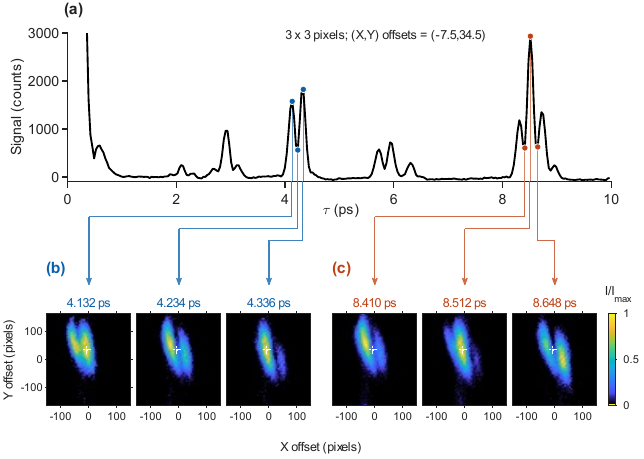}
 \caption{
 Experimental delay scan and corresponding spatial patterns.
 (a) Mean signal from a fixed $3\times3$-pixel region,
 marked by white crosses in the images, after subtraction
 of a constant baseline. Connectors identify the frames
 in (b) near the nitrogen half revival and (c) near the
 full nitrogen revival, where nitrogen and oxygen responses
 overlap. Each image is normalized to its own maximum,
 preserving the relative brightness of features within
 that frame.
 }
 \label{fig:experimental_trace}
\end{figure}

Figure~\ref{fig:experimental_trace}(a) follows one detector
region through successive delays. The recurrent structures in the temporal trace of Fig.~\ref{fig:experimental_trace}(a) arise from rotational
revivals. Femtosecond excitation creates coherences between
rotational states. These contributions initially evolve
out of phase because they oscillate at different frequencies.
The nearly regular spacing of the rotational Raman
frequencies allows them to rephase at later delays,
producing recurrent features in the measured
signal~\cite{felker1992rotational,stapelfeldt2003colloquium}.
The nominal full-revival periods are approximately
$8.4\,\mathrm{ps}$ for nitrogen and $11.6\,\mathrm{ps}$
for oxygen, with additional fractional revivals between
these full recurrences~\cite{raveesh2025exploring}. Hereafter, $T_{\mathrm{rev}}$ denotes the nitrogen
full-revival period.
Thus, the nitrogen structures near $4.2$ and $8.4\,\mathrm{ps}$
correspond to its half and full revivals, respectively. 

On the other hand, Fig.~\ref{fig:experimental_trace}(b) and
(c) show how the signal is distributed across the camera
at each selected delay. The relative brightness of the
lobes changes as the probe is scanned, with the dominant
feature moving from one lobe to the other. This intensity
swing is visible within the independently normalized images;
their colour scales do not compare absolute brightness
between frames.

Interpreting these spatial features requires both the
position-dependent molecular evolution and the optical
amplitudes and phases contributing to each camera pixel.
The following model therefore connects local excitation
and probing to coherent propagation through the collection
system.

\section{Model of spatio-temporal Raman coherence}
\label{sec:source_model}

A temporal CRS calculation describes the molecular response
as a function of excitation--probe delay
~\cite{mukamel1999principles,Rigneault2018}.
Here, we retain the spatial variation of that delay together
with the optical phase of the emitted field. The nonlinear
response remains locally driven, but fields generated at
different positions can subsequently interfere at the
detector. Figure~\ref{fig:geometry_time} illustrates the
timing part of this description; the derivation is provided in Appendix~\ref{app:source}.

We use an effective transverse source plane at $z=0$,
with laboratory coordinates $\rv=(x,y)$.
Longitudinal generation is represented by a common factor,
assuming a uniform, phase-matched interaction length and
negligible transverse reshaping during generation.
This is a reduced source-plane model rather than an
explicit integration over the full three-dimensional volume.

For planar pulse fronts, the pump-envelope maxima arrive
at position-dependent times $T_1(\rv)$ and $T_2(\rv)$.
Their maxima coincide at the origin at $t=0$. For the equal Gaussian
pulse durations used here, the local excitation is centred
at $T_{\mathrm{exc}}=(T_1+T_2)/2$.
We denote by $\tau$ the experimentally scanned probe delay
relative to the coincident pump maxima at the origin.
The crossing geometry adds a position-dependent arrival-time
shift $T_3(\rv)$, defined such that $T_3(\boldsymbol 0)=0$.
The probe maximum therefore arrives at laboratory time
$t=\tau+T_3(\rv)$. The elapsed time (hereafter, also referred to as molecular delay) between the local
excitation centre and the probe maximum is
\begin{equation}
 \delta(\rv;\tau)
 =\tau+T_3(\rv)-T_{\mathrm{exc}}(\rv)
 =\tau+\bm b\cdot\rv ,
 \label{eq:age}
\end{equation}
where $\bm b$ is the transverse delay gradient, with units
of time per length. The last equality follows from the
planar pulse fronts and chosen timing origins
~\cite{paskover2007single,paskover2010four}.

\begin{figure}[!htbp]
 \centering
 \includegraphics[width=11.25cm]{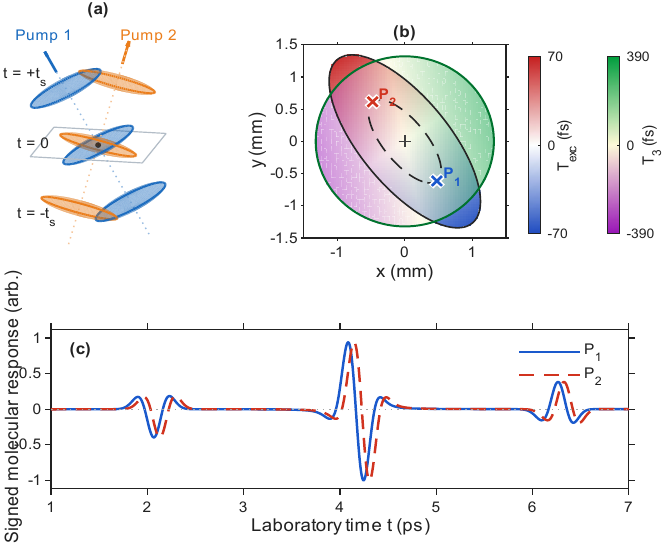}
 \caption{
 Spatially dependent excitation and probing.
 (a) Pump envelopes at three laboratory times,
 $-t_s$, $0$, and $+t_s$, shown together.
 Blue and orange identify pumps 1 and 2; the schematic
 angles, widths and time scale are chosen for visibility.
 (b) Local excitation time $T_{\mathrm{exc}}$ (blue--white--red)
 and probe arrival time $T_3$ (purple--yellow--green),
 referenced to the origin, for planar pulse fronts and
 $50\,\mathrm{fs}$ pump intensity FWHM.
 Solid and dashed black contours mark $5\%$ and $50\%$
 of the maximum pump excitation-amplitude weight,
 respectively. The probe footprint is shown at $50\%$
 opacity with a green $1/e^2$ intensity boundary.
 Positions $P_1$ and $P_2$ lie on opposite sides of the
 origin at the $50\%$ excitation-amplitude contour.
 (c) Signed finite-pulse nitrogen responses at these
 positions versus laboratory time, retaining their local
 excitation weights and using one amplitude normalization.
 Their displacement follows from the different excitation
 times. Probing and optical propagation are excluded in (c).
 }
 \label{fig:geometry_time}
\end{figure}

All three pulses are represented by Gaussian temporal
field envelopes with $50\,\mathrm{fs}$ intensity FWHM.
Their common transverse field envelope is
$A(\rv)=\exp[-(x^2+y^2)/w^2]$, where $w$ is the
$1/e^2$ intensity radius in the source plane.
For these envelopes, the complex third-order polarization
can be written
\begin{equation}
 \begin{aligned}
 \mathcal P^{(3)}(\rv,t;\tau)
 ={}&P_0 A^3(\rv)\eta_{12}(\rv)
 g_3[t-\tau-T_3(\rv)]\\
 &\times Q_{T,p}[t-T_{\mathrm{exc}}(\rv)]
 \exp[\ii\bm K_\perp\cdot\rv+\ii\Psi(\rv)] .
 \end{aligned}
 \label{eq:polarization}
\end{equation}
Here, $P_0$ contains the incident field amplitudes,
$\eta_{12}$ describes the loss of pump temporal coincidence
away from the origin, and $g_3$ is the probe field envelope.
The response $Q_{T,p}$ includes the finite excitation-pulse
durations and the rotational dynamics at temperature $T$
and pressure $p$. The optical phase contains the transverse
wavevector combination
$\bm K_\perp=\kv_{1\perp}-\kv_{2\perp}+\kv_{3\perp}$
and the curvature contribution
$\Psi=\psi_1-\psi_2+\psi_3$.
The minus signs arise from conjugation of pump 2.
Appendix~\ref{app:source} specifies the
molecular response and the spatial and temporal factors
in Eq.~\eqref{eq:polarization}.

\section{Coherent propagation and camera detection}
\label{sec:propagation}

We use scalar paraxial diffraction to propagate the complex
source field through the collection system
~\cite{goodman2017,pedrotti2017introduction}.
The propagation kernel is evaluated at the signal carrier
wavenumber $k_{\mathrm s}$, neglecting its frequency
dependence across the signal bandwidth while retaining
the time-dependent field envelope.

For the idealized collection geometry considered here,
the effective source plane lies one focal length $f_2$
before an aberration-free thin lens, and the CCD lies
a distance $L$ after it. The aperture and selection mask
are assumed not to clip the collected signal.
Fresnel propagation to the lens, multiplication by its
quadratic phase, and subsequent propagation over $L$ give
the detector field~\cite{goodman2017,fienup2024fourier}.
Using $U_0=C_{\mathrm{gen}}\mathcal P^{(3)}$ as the initial field disturbance and
integrating the detected intensity over time yields
\begin{equation}
 \begin{aligned}
 I_{\mathrm{CCD}}(\boldsymbol{R};\tau)
 \propto{}&
 \int_{-\infty}^{\infty}
 \Bigg|
 \int_{\mathbb R^2}
 \mathcal P^{(3)}(\rv,t;\tau)\\
 &\quad\times
 \exp\!\left[
 \frac{\ii k_{\mathrm s}(f_2-L)}{2f_2^2}|\rv|^2
 -\frac{\ii k_{\mathrm s}}{f_2}\boldsymbol{R}\cdot\rv
 \right]\,\dd^2\rv
 \Bigg|^2\,\dd t .
 \end{aligned}
 \label{eq:ccdintensity}
\end{equation}
Both $\rv=(x,y)$ and $\boldsymbol{R}=(X,Y)$ are physical transverse coordinates;
CCD indices are converted using the $16\,\mu\mathrm m$
pixel pitch. Fields from all contributing source positions
are combined at the same laboratory time before taking
the squared modulus. The outer integral accounts for the
time-integrated detection. The source-to-lens and lens-to-camera propagation steps
are given in Appendix~\ref{app:propagation}.

At $L=f_2$, the source-coordinate quadratic phase in
Eq.~\eqref{eq:ccdintensity} vanishes, and the detector
samples a spatial Fourier plane. At other distances,
this phase changes the interference and hence the
recorded pattern. Collimation therefore does not by
itself preserve the source intensity distribution.
An image of the interaction plane requires an imaging
geometry with the appropriate object and image distances.

This distinction matters because the spatial distribution
is the measured observable. Under lossless propagation
and complete collection, redistribution across a beam
can preserve its total spectral energy while changing
the intensity at individual camera pixels.
The collection geometry and detector position therefore
participate directly in the interpretation of a
spatially encoded temporal signal.

\begin{figure}[!htbp]
 \centering
  \includegraphics[width=11.25cm]{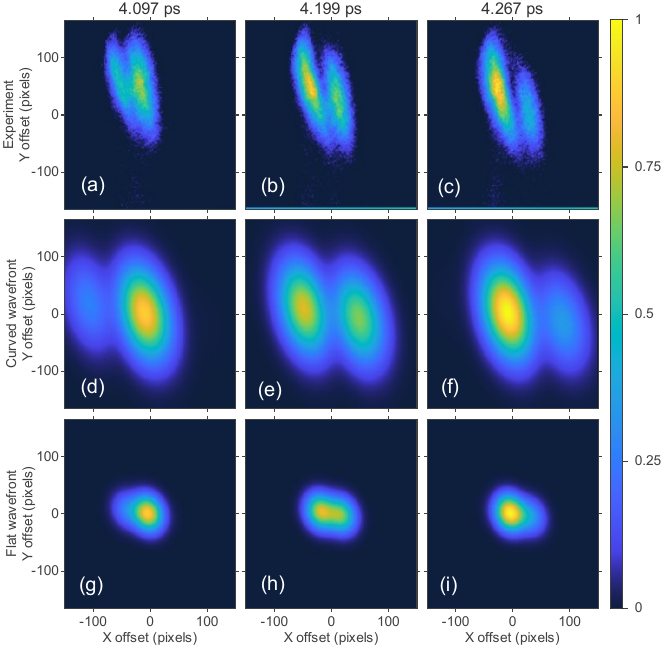}
 \caption{
 Experimental and calculated nitrogen signals near the
 half revival at $\tau=4.097$, $4.199$ and
 $4.267\,\mathrm{ps}$ (columns).
 (a)--(c) Experimental CCD distributions.
 (d)--(f) Calculations from Eq.~\eqref{eq:ccdintensity}
 retaining the quadratic source phase $\Psi(\rv)$.
 (g)--(i) Calculations with $\Psi(\rv)=0$.
 Both calculations use identical amplitudes, molecular
 responses, pulse-arrival-time maps, linear spatial
 phases and ideal collection optics, without additional
 astigmatism.
 Each row uses one maximum across its three panels.
 Experimental coordinates are relative to the crop
 centre, with $16\,\mu\mathrm m$ pixel pitch.
 Theoretical coordinates are relative to the nominal
 chief ray and scaled by $0.65$ in both directions for
 both calculated rows. The comparison therefore concerns
 spatial structure and temporal evolution rather than
 absolute size or intensity.
 }
 \label{fig:flat_vs_curved}
\end{figure}

Figure~\ref{fig:flat_vs_curved} compares the measurements
with calculations retaining and excluding the nominal
source-wavefront curvature. Including curvature captures
the qualitative displacement of the signal and the
redistribution of intensity between the lobes; removing
it gives a substantially more compact pattern.
Differences remain in the lobe widths, elongation and
orientation.

The extended overlap was obtained with beams entering
a common focusing lens at different positions and angles,
making the optical conditions difficult to characterize
completely. Residual defocus, aberrations and spatial
variations of pulse arrival time are not fully specified
by the present forward model.
The calculation therefore identifies mechanisms that
shape the recorded patterns without uniquely determining
the experimental optical configuration.
To describe their combined effect quantitatively, we
also consider a shared detector-plane calibration.

\subsection{Effective optical calibration}
\label{sec:spatiotemporal_calibration}

The camera records intensity rather than the complex field,
but relative optical phases affect the measurement through
interference. We therefore calibrate a field model and
compare its predicted intensity with the measured scan.
The rotational field is represented by
\begin{equation}
 U_{\mathrm{CCD}}^{\mathrm{rot}}(\boldsymbol{R},t;\tau)
 =
 \int
 K_{\mathrm{cal}}(\boldsymbol{R},t-\tau,\Delta)
 Q_{T,p}(t-\Delta)\,\dd\Delta .
 \label{eq:calibration_field}
\end{equation}
The integration variable $\Delta$ labels the response-time
shifts contributing at a detector position; it is distinct
from the local molecular delay $\delta(\rv;\tau)$ in
Eq.~\eqref{eq:age}. The complex kernel describes their
relative amplitudes, phases and probe sampling.
Its parameters and overall intensity scale are shared
across the fitted delay scan.

Nonadiabatic excitation can produce both oscillating
rotational coherences and a redistribution of rotational-state
populations. The latter can leave a nonoscillating anisotropy
in the distribution of molecular axes: some directions remain
more probable than others after the excitation pulses have
passed. This contribution is known as permanent, or static,
alignment~\cite{stapelfeldt2003colloquium,owschimikow2011coherence} and can relax through collisions ~\cite{vieillard2013field}. When sampled by the probe, this anisotropic response
produces a field that can interfere with the transient
rotational field.
Because the transient response changes sign between the
two lobes shown above, this interference can enhance one lobe and
suppress the other~\cite{hosseinnia2026spatial}.
The effect can be modeled by an effective
real-valued amplitude $Q_{\mathrm{perm}}(\boldsymbol{R})$, varying
smoothly across the overlap and taken as constant in time
within the narrow half-revival calibration window.
The field $U_{\mathrm{CCD}}^{\mathrm{perm}}$ is thus obtained
from Eq.~\eqref{eq:calibration_field} by replacing
$Q_{T,p}(t-\Delta)$ with $Q_{\mathrm{perm}}(\boldsymbol{R})$. We retain this interference while neglecting the smaller
permanent-alignment-only intensity. Evaluating the latter
with the nitrogen-calibrated kernel gives a maximum of
approximately $12$ camera counts, compared with measured
revival peak intensities of approximately
$1600$--$2000$ counts. Its omission is therefore a
sub-percent approximation on the scale of the bright
revival features.

\begin{figure}[!htbp]
 \centering
  \includegraphics[width=11.25cm]{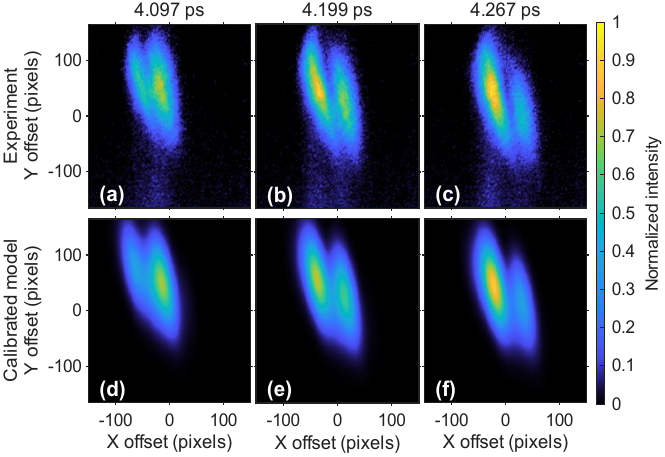}
 \caption{
 Nitrogen signal near the half revival.
 (a)--(c) Experimental images at $\tau=4.098$, $4.200$ and
 $4.268\,\mathrm{ps}$.
 (d)--(f) Corresponding calculations using the shared calibrated
 kernel and effective permanent-alignment contribution.
 All panels share one display normalization and colour scale.
 Coordinates are pixel offsets from the crop centre.
 Experimental spatial backgrounds are retained; calculations
neglect the small permanent-alignment-only intensity and
contain no camera background.}
 \label{fig:numerical_fit}
\end{figure}

To first order in the permanent-alignment field, the
molecular signal is
\begin{equation}
 \begin{aligned}
 I_{\mathrm{CCD}}^{\mathrm{mol}}(\boldsymbol{R};\tau)
 \simeq{}&
 \int_{-\infty}^{\infty}
 \Bigl(
 |U_{\mathrm{CCD}}^{\mathrm{rot}}|^2\\
 &\quad+
 2\,\mathrm{Re}\!\left[
 U_{\mathrm{CCD}}^{\mathrm{rot}}
 (U_{\mathrm{CCD}}^{\mathrm{perm}})^*
 \right]
 \Bigr)\,\dd t .
 \end{aligned}
 \label{eq:calibration_signal}
\end{equation}
The field arguments $(\boldsymbol{R},t;\tau)$ are suppressed for
clarity. This approximation neglects the small
permanent-only optical intensity; it does not assume
that this contribution was removed by the experimental
background correction.

The optical and alignment coefficients are fitted jointly
to the room-temperature nitrogen half-revival scan.
The molecular response, $50\,\mathrm{fs}$ pulse durations
and experimental delay calibration remain fixed.
Background estimates from outside the signal region are
used in preparing the fitting data; no measured camera
background is added to the calculated molecular images.
This effective parameterization was developed through
successive refinements and is not a unique optical
reconstruction. Its purpose is to reproduce the principal
scan features with shared parameters and examine their
applicability at other delays and to other molecular
responses. The kernel, fitted coefficients and numerical specification
are given in Appendix~\ref{app:calibration}.

Figure~\ref{fig:numerical_fit} compares the calibrated calculation
with the half-revival images used in Fig.~\ref{fig:flat_vs_curved}.
The agreement improves in the lobe dimensions, orientation and
displacement, and in the redistribution of intensity between
the lobes. Differences remain in their detailed curvature and
spatial structure. The fit thus provides an effective description
of the optical mixing at the detector, without assigning each
fitted feature to a particular lens or alignment error.

\begin{figure}[!htbp]
 \centering
  \includegraphics[width=11.25cm]{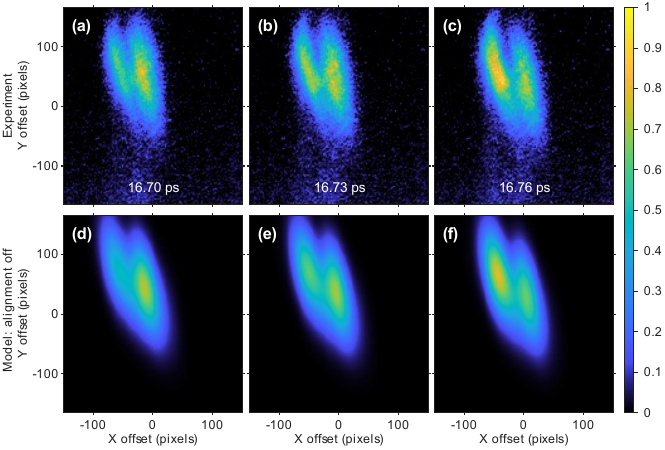}
 \caption{
 Transfer of the half-revival calibration to nitrogen near
 $2T_{\mathrm{rev}}$.
 (a)--(c) Experimental images at $\tau=16.70$, $16.73$ and
 $16.76\,\mathrm{ps}$.
 (d)--(f) Calculations retaining the optical kernel and overall
 intensity scale of Fig.~\ref{fig:numerical_fit}, with
 $Q_{\mathrm{perm}}=0$.
 All panels share one display normalization and colour scale;
 coordinates are pixel offsets from the crop centre.
 Experimental spatial backgrounds are retained; calculations
 contain no camera background.}
 \label{fig:two_t_rev}
\end{figure}

We next retain the calibrated kernel and overall intensity scale
and evaluate the nitrogen response near $2T_{\mathrm{rev}}$.
The molecular parameters, linewidths, experimental delay
calibration and $50\,\mathrm{fs}$ pulse durations remain unchanged.
For this later window we set $Q_{\mathrm{perm}}=0$.
This is an assumption about the remaining alignment contribution,
not a measurement of its relaxation time; its dependence on
excitation and collisions is discussed in
Refs.~\cite{ramakrishna2005intense,vieillard2013field}.
Figure~\ref{fig:two_t_rev} reproduces the principal lobe positions,
orientation and changing relative brightness, while retaining
differences in the detailed intensity distribution.
The comparison supports the applicability of the calibrated
optical mapping across separated delay windows in this arrangement.

\begin{figure}[!htbp]
 \centering
 \includegraphics[width=11.25cm]{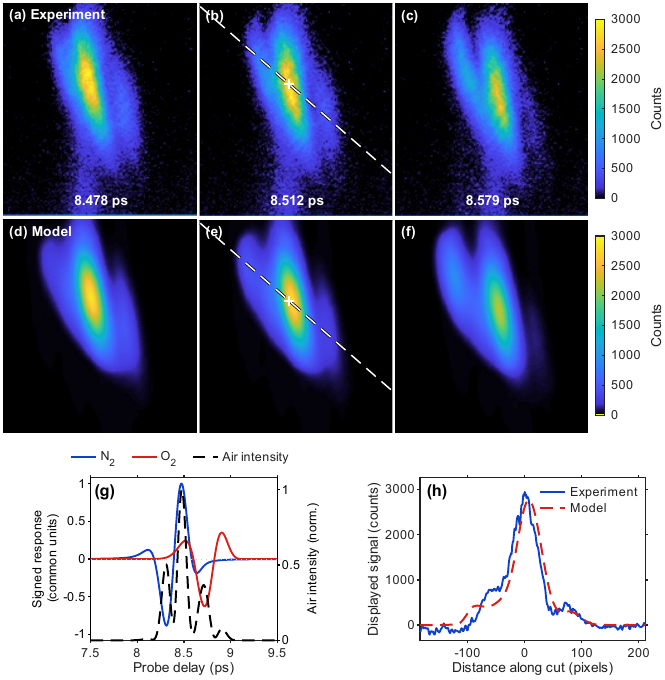}
 \caption{
 Spatially encoded nitrogen and oxygen responses in air.
 (a)--(c) Experimental images at $\tau=8.478$, $8.512$ and
 $8.579\,\mathrm{ps}$.
 (d)--(f) Calculated combined responses, retaining the effective
 permanent-alignment contribution and using one common intensity
 multiplier for all three frames. Both rows use the same count scale.
 (g) Signed nitrogen and oxygen responses after $50\,\mathrm{fs}$
 excitation, on a common field scale, and their coherently combined
 intensity sampled by a $50\,\mathrm{fs}$ probe (right axis,
 normalized). This molecular reference omits permanent alignment
 and the detector kernel.
 (h) Experimental and calculated profiles along the dashed cuts
 in (b,e), using a three-pixel transverse average and the same
 multiplier as the calculated images.}
 \label{fig:air_overlap}
\end{figure}
The extended overlap also permits features from different
molecules to appear within one encoded temporal window.
Figure~\ref{fig:air_overlap} shows measurements near the full
nitrogen revival in air, where both nitrogen and oxygen contribute. The molecular reference in panel (g) locates their
overlapping temporal features, while panel (h) compares
the measured and calculated spatial profiles along the
indicated cut. The calculated combined response captures the principal spatial
features and their evolution, although discrepancies remain in
the brightness and line-cut shape.
A single intensity multiplier is determined from all three
displayed frames and applied to their calculated images and
line cut. This comparison illustrates the potential for
multispecies detection when the overlap size and crossing angles
provide a sufficiently broad temporal window.

Calibration is therefore useful for interpreting the present
measurements despite incomplete knowledge of the optical fields.
The remaining discrepancies nevertheless favour an experimental
arrangement with controlled beam sizes and crossing angles,
followed by imaging of a defined interaction plane, so that the
spatial encoding can be predicted more directly.

\section{Conclusions}
\label{sec:conclusions}

CRS using a single femtosecond laser
source for space-time mapping of rotational dynamics has been examined. The analysis identifies the roles of excitation geometry, molecular delay, finite probe sampling, and phase-front curvature. It also distinguishes between imaging and detection in a spatial Fourier plane, showing that CCD position and propagation through the collection optics are integral to interpreting the measurement.

A shared field-level calibration improves agreement with the nitrogen
half-revival scan and reproduces the principal features at a later
revival using the same optical kernel. The comparison with overlapping
nitrogen and oxygen responses also illustrates the potential for
multispecies detection within a sufficiently broad encoded temporal
window. Together, these results support the potential of the method
for diagnosing instrumental phase effects and for
thermometry~\cite{raveesh2025exploring,hosseinnia2026spatial,Vergari:26}.
They also identify the experimental controls needed to make
single-shot time-domain detection quantitatively reliable.

Permanent alignment remains an unresolved contribution to the
quantitative interpretation. Its interference with the transient
rotational response changes the relative lobe intensities, while
its dependence on local excitation intensity and its collisional
relaxation are represented only approximately here. Establishing
these dependencies will require dedicated measurements and
modelling, and remains an important step towards quantitative
thermometry and multispecies analysis.

Although calibration is useful for the present arrangement, improved optical control should ultimately enable a simpler and more predictive model.

\section*{Funding}
This study was performed
within the Italian project “RICERCA E SVILUPPO DI
TECNOLOGIE PER LA FILIERA DELL’IDROGENO
POR-H2” (“Research and Development of Technologies
for Hydrogen Chain,” No. POR-H2, No. WP2, and No. LA2.2.5), funded by the European Union
(NextGenerationEU) through the Italian Ministry of
Environment and Energy Security, under the National
Recovery and Resilience Plan (PNRR, Mission 2,
Component 2, Investment 3.5, Project Code
No. I83C22001170006).

\clearpage
\appendix
\numberwithin{equation}{section}
\numberwithin{figure}{section}
\numberwithin{table}{section}
\renewcommand{\thefigure}{\thesection\arabic{figure}}
\renewcommand{\thetable}{\thesection\arabic{table}}
\input{appendix}

\FloatBarrier
\begingroup
\small
\bibliographystyle{unsrt}
\bibliography{references}
\endgroup
\end{document}

%% file: appendix.tex
\section*{Appendix}
\section{Source polarization and local molecular age}
\label{app:source}
\label{s:source}

We specify the factors in Eq.~\eqref{eq:polarization} for a transverse
source plane $\rv=(x,y)^{\mathsf T}$ with uniform temperature and
pressure. The causal rotational response and its finite-excitation
convolution are
\begin{align}
 R_{T,p}(s)&=\sum_J c_J(T)\sin(\Omega_Js)e^{-\Gamma_J(T,p)s},
 \qquad s\geq0,\nonumber\\
 Q_{T,p}(v)&=\int_0^\infty R_{T,p}(s)B_0(v-s)\,\dd s .
 \label{s:finite_response}
\end{align}
The response vanishes for $s<0$; $c_J$ contains rotational population differences,
Raman strengths and fixed polarization factors, $\Omega_J$ includes
centrifugal distortion, and $\Gamma_J$ describes coherence decay%
~\cite{martinsson1996oxygen,miller2011single,stauffer2012communication,marrocco2014time,raveesh2023interferometric}.

For planar pulse fronts, unit propagation directions $\nv_j$ and group
velocities $v_{gj}$ determine the local arrival times%
~\cite{paskover2007single,paskover2010four}:
\begin{equation}
 T_j(\rv)=\frac{\nv_{j\perp}\cdot\rv}{v_{gj}},\qquad
 g_j(v)=e^{-\zeta_jv^2},\qquad
 \zeta_j=\frac{2\ln2}{\Delta t_j^2}.
 \label{s:arrival}
\end{equation}
Here $\nv_{j\perp}$ is the projection onto the source plane,
$\Delta t_j=50\,\fs$ is the intensity FWHM, and the actual probe
arrival is $\tau+T_3$. All $T_j$ vanish at the origin.
Completing the square in the pump product gives
\begin{align}
 g_1(t-T_1)g_2^*(t-T_2)&=\eta_{12}B_0(t-T_{\mathrm{exc}}),\nonumber\\
 T_{\mathrm{exc}}&=\frac{\zeta_1T_1+\zeta_2T_2}{\zeta_1+\zeta_2},
 \qquad B_0(v)=e^{-(\zeta_1+\zeta_2)v^2},\nonumber\\
 \eta_{12}&=\exp\!\left[-\frac{\zeta_1\zeta_2}{\zeta_1+\zeta_2}
 (T_1-T_2)^2\right].
 \label{s:pumpoverlap}
\end{align}
Thus the common Gaussian field envelope $A=e^{-|\rv|^2/w^2}$,
with $1/e^2$ intensity radius $w$, gives the excitation-amplitude
weight $W_{12}=A^2\eta_{12}$ shown in Fig.~\ref{fig:geometry_time}.
The delay gradient in Eq.~\eqref{eq:age} is
\begin{equation}
 \bm b=\frac{\nv_{3\perp}}{v_{g3}}-
 \frac{\zeta_1\nv_{1\perp}/v_{g1}+\zeta_2\nv_{2\perp}/v_{g2}}
 {\zeta_1+\zeta_2}.
 \label{s:age}
\end{equation}

For $\kv_j=k_j\nv_j$, the quadratic optical phase is
\begin{equation}
 \psi_j(\rv)=\frac{k_j}{2}\rv^{\mathsf T}\Hv_j\rv,
 \qquad
 \Hv_j=\frac{\Id-\nv_{j\perp}\nv_{j\perp}^{\mathsf T}}{\mathcal R_j}.
 \label{s:curvature}
\end{equation}
This specialization describes a spherical wavefront with its axis
through the origin; $\mathcal R_j<0$ denotes convergence.
A general real symmetric $\Hv_j$ permits unequal transverse
curvatures. The expression follows from the quadratic optical path
$[|\rv|^2-(\nv_{j\perp}\cdot\rv)^2]/(2\mathcal R_j)$%
~\cite{hecht2017optics}. We take $k_1=k_2=k_0=n(\omega_0)\omega_0/c$ and
$k_3=n(\omega_3)\omega_3/c$, where $\omega_0$ and $\omega_3$ are
the pump and probe carrier frequencies. Curvature is evaluated at the carrier
frequency; pulse-front curvature is omitted. Consequently,
$\bm K_\perp=\kv_{1\perp}-\kv_{2\perp}+\kv_{3\perp}$ and
$\Psi=\psi_1-\psi_2+\psi_3$ enter Eq.~\eqref{eq:polarization} as
optical phases, separately from the molecular age.

With $v=t-\tau-T_3(\rv)$, the local source strength is
\begin{equation}
 I_{\mathrm{src}}(\rv;\tau)\propto
 |P_0|^2 A^6\eta_{12}^2
 \int |g_3(v)|^2|Q_{T,p}[v+\delta(\rv;\tau)]|^2\,\dd v .
 \label{s:source_intensity}
\end{equation}
Optical phase cancels in this local quantity but must be retained
when adding fields from different source positions at the detector.

\section{Propagation through the collection optics}
\label{app:propagation}
\label{s:propagation}

The effective thin source emits $U_0=C_{\mathrm{gen}}\mathcal P^{(3)}$,
where a common $C_{\mathrm{gen}}$ represents uniform phase-matched
longitudinal buildup. Place this source one focal length $f_2$
before the ideal collection lens and the detector a distance $L$
after it. The pupil and selection mask do not clip the field.
Scalar Fresnel propagation is evaluated at
$k_{\mathrm s}=2\pi/\lambda_{\mathrm s}$, neglecting its variation
across the bandwidth~\cite{goodman2017,pedrotti2017introduction}.

Propagation to the lens followed by its phase transmission cancels
the lens-coordinate quadratic phase, leaving
\begin{equation}
 U_{\mathrm L}^{+}(\bm\rho)=
 \frac{e^{\ii k_{\mathrm s}f_2}}{\ii\lambda_{\mathrm s}f_2}
 \int U_0(\rv)
 e^{\ii k_{\mathrm s}|\rv|^2/(2f_2)
 -\ii k_{\mathrm s}\bm\rho\cdot\rv/f_2}\,\dd^2\rv .
 \label{s:after_lens}
\end{equation}
The common arguments $(t;\tau)$ are suppressed here. Subsequent
propagation is
\begin{equation}
 U_{\mathrm{CCD}}(\boldsymbol R)=
 \frac{e^{\ii k_{\mathrm s}L}}{\ii\lambda_{\mathrm s}L}
 \int U_{\mathrm L}^{+}(\bm\rho)
 e^{\ii k_{\mathrm s}|\boldsymbol R-\bm\rho|^2/(2L)}\,\dd^2\bm\rho .
 \label{s:detector_propagation}
\end{equation}
The Gaussian integral over $\bm\rho$ gives
$\ii\lambda_{\mathrm s}L\exp[-\ii k_{\mathrm s}L|\rv/f_2+\boldsymbol R/L|^2/2]$.
Its term in $|\boldsymbol R|^2$ cancels the corresponding phase
from expanding Eq.~\eqref{s:detector_propagation}, while its source-coordinate term
combines with that in Eq.~\eqref{s:after_lens} to give
\begin{equation}
 \begin{aligned}
 U_{\mathrm{CCD}}(\boldsymbol R,t;\tau)
 ={}&\frac{e^{\ii k_{\mathrm s}(f_2+L)}}{\ii\lambda_{\mathrm s}f_2}
 \int U_0(\rv,t;\tau)\\
 &\times\exp\!\left[
 \frac{\ii k_{\mathrm s}(f_2-L)}{2f_2^2}|\rv|^2
 -\frac{\ii k_{\mathrm s}}{f_2}\boldsymbol R\cdot\rv
 \right]\dd^2\rv .
 \end{aligned}
 \label{s:ccd_field}
\end{equation}
All transverse integrals cover $\mathbb R^2$; a common flight time is
absorbed into $t$. The factor containing $f_2-L$ depends on the
integration coordinate $\rv$ and therefore remains inside the field
sum. Time integration of $|U_{\mathrm{CCD}}|^2$ gives
Eq.~\eqref{eq:ccdintensity}. The Fourier-plane limit is $L=f_2$;
imaging the source requires different object and image distances.

\section{Retained nitrogen calibration}
\label{app:calibration}
\label{s:calibration}

The shared kernel, overall gain and effective permanent-alignment
amplitude were fitted jointly to the nitrogen half-revival scan at
$295\,\mathrm K$ and $1\,\mathrm{bar}$, with molecular response,
$50\,\fs$ pulse durations and measured delays fixed. Background
estimates outside the signal region prepare the fitting data but
are not added to calculated images. The retained solution passed
numerical-accuracy checks; the optimizer did not report convergence.
The calibration is an effective description, not a unique recovery
of unmeasured optical phase.

\subsection{Coordinates and spatial coefficients}

For column and row indices in the $300\times330$-pixel crop, define
\begin{equation}
 \xi=\frac{X_{\mathrm{px}}-150.5}{165},\qquad
 \eta=\frac{Y_{\mathrm{px}}-165.5}{165},\qquad
 \boldsymbol R=165s_{\mathrm{pix}}(\xi,\eta)^{\mathsf T},
 \label{s:normalized_coordinates}
\end{equation}
where $s_{\mathrm{pix}}=16\,\mu\mathrm m$. Times in the numerical
normalizations are in ps. The fixed reference scales are
\begin{equation}
 \mathcal N_{\mathrm{pr}}=\left[\int|g_3(v)|^2\,\dd v\right]^{1/2},
 \qquad \Qref=\max_t|Q_{295\,\mathrm K,1\,\mathrm{bar}}(t)|.
 \label{s:normalization}
\end{equation}
They retain their reference values when predicting other responses.
The common intensity scale is $G\geq0$.
The detector intensity envelope $A_{\mathrm{cal}}$, distinct from
the source field envelope $A$, uses rotated coordinates
\begin{align}
 \xi_{\parallel}&=(\xi-\xi_c)\cos\vartheta+(\eta-\eta_c)\sin\vartheta,
 \nonumber\\
 \xi_{\perp}&=-(\xi-\xi_c)\sin\vartheta+(\eta-\eta_c)\cos\vartheta,
 \qquad r_{\mathrm e}^2=(\xi_{\parallel}/a)^2+(\xi_{\perp}/b)^2,
 \label{s:ellipse}
\end{align}
and
\begin{equation}
 \begin{aligned}
 A_{\mathrm{cal}}={}&
 \left[(1-\epsilon)e^{-\ln2\,r_{\mathrm e}^2}
 +\frac{\epsilon}{[1+(2^{2/3}-1)r_{\mathrm e}^2]^{3/2}}\right]\\
 &\times e^{s_{\parallel}\tanh(\xi_{\parallel}/a)
 +s_{\perp}\tanh(\xi_{\perp}/b)} .
 \end{aligned}
 \label{s:calibrated_envelope}
\end{equation}
The Gaussian and Moffat-type contributions share HWHM axes $a,b$%
~\cite{trujillo2001effects}; $0\leq\epsilon\leq1$ controls the tails.
The bounded hyperbolic-tangent factors allow asymmetry without
preventing tail decay. Table~\ref{s:envelope_table} lists the fit.
The delay, phase and alignment terms are
\begin{align}
 \delta_c/\fs&\simeq24+586\xi+65\eta-2\xi^2-2\xi\eta-10\eta^2,
 \nonumber\\
 \theta&\simeq-0.65\xi-0.355\eta,\qquad \kappa\simeq0.05,
 \nonumber\\
 Q_{\mathrm{perm}}/\Qref&\simeq0.20\tanh(-0.09+0.57\xi+0.31\eta).
 \label{s:timing_phase_alignment}
\end{align}
The quadratic delay permits curved equal-delay contours and the
linear phase permits spatially varying interference%
~\cite{akturk2010spatio,Mills:86}. The last line bounds an effective
field amplitude, not an alignment fraction~\cite{kim2011unified}.
It is time independent only within the fitted window; no relaxation
law is inferred.

\begin{table}[!htbp]
 \centering
 \caption{Retained nitrogen fit, rounded for presentation.
 Left: detector-envelope coefficients and reference normalization.
 Right: dimensionless delay-profile coefficients; $c_1=1$ is fixed.
 Calculated images retain the original unrounded values.}
 \label{s:envelope_table}\label{s:profile_table}
 \begin{tabular}{lrlr@{\qquad}crr}
 \toprule
 Parameter & Value & Parameter & Value & $j$ & $\mathrm{Re}\,c_j$ & $\mathrm{Im}\,c_j$\\
 \midrule
 $\xi_c$ & $-0.046$ & $\eta_c$ & $0.211$ & 2 & $-0.790$ & $0.124$\\
 $a$ & $0.464$ & $b$ & $0.190$ & 3 & $-1.508$ & $-0.238$\\
 $\vartheta$ (rad) & $-1.076$ & $\epsilon$ & $2.7\times10^{-5}$ & 4 & $0.006$ & $-0.010$\\
 $s_{\parallel}$ & $-0.192$ & $s_{\perp}$ & $-0.184$ & 5 & $1.266$ & $0.091$\\
 $G$ & $1.13\times10^7$ & $\Qref$ & $4.73\times10^{-16}$ & & &\\
 \bottomrule
 \end{tabular}
\end{table}

\subsection{Relative-delay profile and final kernel}

Let $u=t-\tau$ and $q=\Delta-\delta_c(\boldsymbol R)$, with the
response-time shift $\Delta$ defined in
Eq.~\eqref{eq:calibration_field}. The complex profile $h$ describes
coherent mixing of nearby response times; its terms are not assigned
to separate optical mechanisms. For
$(w_n,w_b,w_L)=(40,120,200)\,\fs$, use
\begin{align}
 a_q&=e^{-\frac12(q/w_b)^4},\quad
 b_1=a_qe^{-4\ln2(q/w_n)^2},\quad
 b_2=a_qe^{-4\ln2(q/w_b)^2},\nonumber\\
 b_3&=\frac{a_q}{1+4(q/w_L)^2},\quad
 b_4=(q/w_b)b_2,\quad b_5=(q/w_b)^2b_2,\nonumber\\
 h(q)&=\sum_{j=1}^5 c_j\frac{b_j(q)}{N_j},\qquad
 N_j=\sum_\ell w_\ell|b_j(q_\ell)|.
 \label{s:exact_profile}
\end{align}
The super-Gaussian window suppresses distant-delay contributions%
~\cite{moreno2020algorithm}; $b_4$ allows asymmetry and $b_5$ changes
the shoulders symmetrically. Trapezoidal weights $w_\ell$ on
$q_\ell=-0.300:0.00125:0.300\,\ps$ give $N_j$ in ps and $h$ in
$\ps^{-1}$. Absolute-area normalization avoids cancellation of the
odd basis function while retaining its sign. These widths describe
relative-delay mixing, not additional laser-pulse durations.

\begin{figure}[!htbp]
 \centering
 \includegraphics[width=11.25cm]{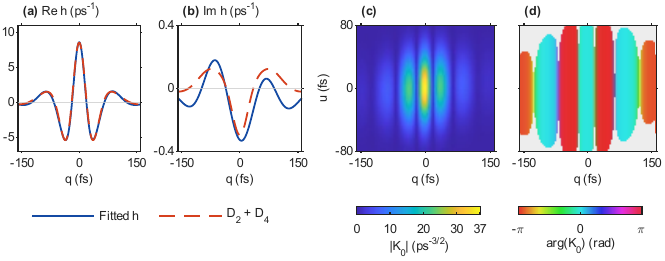}
 \caption{Nitrogen-calibrated profile and reduced kernel.
 (a,b) Real and imaginary parts of $h$ and its Gaussian-derivative
 approximation. (c) Modulus in $\ps^{-3/2}$ and (d) phase of
 $\mathcal K_0(u,q)$ at the crop centre; the axes are relative delay
 $q$ and probe-relative time $u=t-\tau$.
 Grey regions hide phase below 1\% of peak modulus without truncating
 the kernel. Phase is displayed modulo $2\pi$.}
 \label{s:kernel_figure}
\end{figure}

For interpretation, scaled Gaussian derivatives%
~\cite{da1989optical,zauderer1986complex} give
\begin{align}
 D_2(z)&=(1-z^2)e^{-z^2/2},\qquad
 D_4(z)=(1-2z^2+z^4/3)e^{-z^2/2},\nonumber\\
 h_{\mathrm{DG}}(q)&\simeq
 \left[(11.3-0.11\ii)D_2\!\left(\frac{q}{22.6\,\fs}\right)
 -(2.76+0.19\ii)D_4\!\left(\frac{q}{56.5\,\fs}\right)\right]\ps^{-1}.
 \label{s:derivative_fit}
\end{align}
This even, zero-integral approximation has about $8\%$ relative
complex $L^2$ error against $h$ [Fig.~\ref{s:kernel_figure}(a,b)].
Image calculations retain the full five-term profile.

The calibrated kernel is
\begin{equation}
 \boxed{\begin{aligned}
 K_{\mathrm{cal}}(\boldsymbol R,u,\Delta)\simeq{}&
 \frac{\sqrt{G A_{\mathrm{cal}}(\xi,\eta)}}{\Qref\mathcal N_{\mathrm{pr}}}
 h(q)\exp\!\left[-2\ln2\left(\frac{u-0.05q}{50\,\fs}\right)^2\right]\\
 &\times\exp\!\left[-\ii(0.65\xi+0.355\eta)\frac{q}{100\,\fs}\right],
 \qquad q=\Delta-\delta_c(\xi,\eta).
 \end{aligned}}
 \label{s:final_kernel}
\end{equation}
The phase scale $100\,\fs$ is a fixed convention. With
$\kappa\simeq0.05$, contributions $100\,\fs$ apart in $q$ have
probe centres $5\,\fs$ apart. Equations~\eqref{eq:calibration_field}
and \eqref{eq:calibration_signal} then give the fields and signal,
retaining alignment interference while neglecting the small
alignment-only intensity. For air, the nitrogen and oxygen
responses are added coherently before applying the common kernel.

At $\xi=\eta=0$, removal of the spatial amplitude leaves
$\mathcal K_0(u,q)=h(q)g_3(u-\kappa q)/\mathcal N_{\mathrm{pr}}$.
Its modulus and phase appear in Fig.~\ref{s:kernel_figure}(c,d).
Since $g_3$ is real and positive, the phase depends only on $h$;
opposite phases of the central contribution and sidelobes permit
coherent cancellation.

